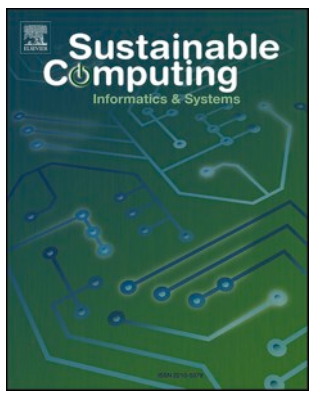

# Energy-efficient SDN routing with deep learning for data center networks

Jaime Lloret [*], Oscar Romero, Antonio Leon

*Universitat Politecnica de Valencia, Camino de Vera s/n, Valencia 46022, Spain*

ABSTRACT

The exponential growth of cloud storage services has led to a sharp increase in energy consumption across data center networks. To address this challenge, we propose a Software-Defined Networking (SDN)-based architecture focused on energy-efficient routing. The core of the system is a novel routing algorithm that combines Shortest Path First (SPF) principles with a deep learning decision module to dynamically select low-energy paths while maintaining quality of service. Network devices exchange status information using a custom extension of the OpenFlow protocol, allowing the SDN controller to make data-driven routing decisions based on real-time energy and performance metrics. The proposed architecture is validated through simulations and experiments on real network topologies, demonstrating energy savings under both synthetic and production-like traffic conditions. Experimental validation using both simulated and real network topologies shows that the proposed GMPC approach reduces energy consumption compared to standard OSPF routing, achieving energy savings of up to 7% in simulated mesh topologies and approximately 5% in real network environments, while maintaining QoS within acceptable thresholds.

## 1. Introduction

In the modern digital economy, organizations increasingly rely on data centers to store information and deliver high-performance services. As user demand and network traffic grow, so does the energy consumption of these facilities. According to the International Energy Agency, global data centers consumed approximately 415 billion kilowatt-hours in 2024, representing nearly 1.5% of total electricity demand worldwide, with further growth expected by 2030.

Energy efficiency has therefore become a critical metric in network design. Although new generations of network equipment provide improved performance per unit of power, additional mechanisms are needed to dynamically manage energy usage in response to changing traffic patterns and service demands.

Data center energy consumption is influenced by multiple factors, including network device configuration [1] and the cooling systems in place. Previous research has explored methods for modeling and reducing power consumption in Software-Defined Networking (SDN) environments [2], including energy-aware routing strategies. However, many existing approaches rely on static thresholds or heuristic rules, which limit their ability to adapt to dynamic and heterogeneous traffic conditions. This limitation motivates the need for a routing mechanism that can adapt its path selection strategy to changing network conditions while jointly considering energy consumption and Quality of Service requirements.

As networks become more complex, traditional management paradigms are increasingly difficult to scale. SDN addresses this challenge by decoupling the control and forwarding planes. The forwarding plane handles packet transmission, while the control plane runs algorithms that program forwarding behavior based on a global view of the network. Given its global view of network topology and status, the SDN controller can execute routing algorithms that optimize path selection according to metrics such as delay, bandwidth, and energy consumption while preserving Quality of Service (QoS) requirements.

In this paper, we propose an SDN based network architecture aimed at reducing the energy consumption of inter data center communication. Centralized control enables global optimization of routing, data access, and resource allocation. The proposed routing algorithm combines traditional SPF principles with a lightweight deep learning decision module, offering a hybrid and data-driven solution for dynamic network conditions. Instead of relying on fixed thresholds, the neural model uses historical and real-time network information to select paths that reduce power consumption while maintaining acceptable Quality of Service (QoS). In this way, the proposed approach aims to reduce both operational and energy costs through intelligent routing that adapts to network conditions. This work addresses this challenge by integrating a lightweight deep learning decision module into the SDN routing process.

* Corresponding author.
*E-mail address:* jlloret@dcom.upv.es (J. Lloret).

Despite the increasing interest in energy-efficient networking, many existing SDN routing approaches rely on static heuristics or threshold-based mechanisms that do not adapt well to dynamic traffic conditions in data center networks. As a result, achieving a balance between energy efficiency and quality of service (QoS) remains a challenging problem in large-scale SDN-based infrastructures. The problem addressed in this work is how to select, in real time, a routing path that reduces energy consumption while maintaining acceptable Quality of Service in dynamic SDN based data center networks. This motivates the use of a more adaptive routing mechanism for dynamic data center environments.

This work focuses on combining an SDN routing architecture for energy aware path selection with a lightweight automatic decision mechanism that selects between precomputed candidate paths according to current network conditions.

The main contributions of this work can be summarized as follows:

- The design of an SDN routing architecture for energy aware path selection, with automatic selection between precomputed candidate paths associated with different routing objectives.

- The definition of the GMPC routing algorithm, which automatically selects between precomputed routing paths associated with energy and bandwidth oriented criteria.

- The integration of a lightweight automatic decision module within the SDN controller to support real-time selection between precomputed routing alternatives.

- An experimental validation using both simulated and real network topologies demonstrating measurable energy savings while maintaining QoS requirements.

The remainder of this paper is organized as follows: Section 2 reviews related work. Section 3 describes the proposed architecture and decision model. Section 4 evaluates its performance through simulation and real-world tests. Section 5 discusses scalability and deployment considerations. Finally, Section 6 presents the conclusions and future research directions.

## 2. Related work

Network device energy consumption has been extensively analyzed in the literature. A detailed analysis of energy consumption in routers, switches, and wireless access points under different topologies and configurations is provided in [1], revealing the impact of configuration choices on power usage. In [2], the power consumption of two SDN devices is assessed, including Open vSwitch and an OpenFlow hardware switch, evaluated under varying conditions.

A hybrid IP/SDN network is addressed in [3], where the coordination between IP and SDN paradigms tackles both traffic load balancing and power consumption minimization through a proposed algorithm. Energy consumption in IT infrastructure and its components is discussed in [4], where an SDN-based dynamic energy management approach is proposed to reduce consumption in cloud data centers. Energy optimization strategies in SDN are also presented in [5], focusing on disabling unused links and leveraging OSPF while considering the energy cost of toggling devices on/off; however, results under heavy traffic were suboptimal.

An OpenFlow extension to manage power in SDN environments is suggested in [6]. In [7], SDN is applied to reduce power consumption for an ISP, achieving capacity compliance with a minimal number of active links. Energy-aware routing of multiple user flows in SDN is addressed in [8], where a priority-based heuristic algorithm is introduced. The use of OpenFlow to monitor and reduce energy use is experimentally tested in [9].

A power-aware traffic engineering approach is introduced in [10], aiming to reduce power consumption by maximizing the number of links that can be put into sleep mode without compromising performance constraints such as utilization and delay. The method uses OSPF LSAs to gather network data and relies on hardware support for sleep mode. A multi-objective routing algorithm for power communication networks based on SDN architecture is discussed in [11], targeting both load balancing and energy efficiency. In [12], a level-by-level switch path selection algorithm is proposed for fat-tree topologies, minimizing energy use through optimal virtual switch connections.

Work in [13] formulates two optimization problems for SDNs to activate only necessary switches and ports under both static and dynamic traffic. Dynamic load balancing in SDNs is explored in [14], highlighting challenges from traffic variability and network growth. More recent studies have further investigated energy- and load-aware routing as well as proactive routing optimization for SDN-based infrastructures, including data center environments [15–17]. The RESDN metric introduced in [18] evaluates energy efficiency by considering link utility intervals. An energy-aware routing and mapping algorithm is described in [19], employing heuristics to address the NP-hard nature of power optimization in SDN networks. SDN-based multi-tenant resource allocation with energy-focused routing is presented in [20], where centralized SDN control helps consolidate traffic to fewer links for energy savings.

Energy-efficient VM management for SDN-based cloud data centers is proposed in [21], using workload thresholds and a 2D Markov chain to manage performance and energy. Work in [22] enhances energy-aware techniques by integrating SLA considerations and real-time resource management. A hybrid SDN wired/wireless data center network is outlined in [23], emphasizing centralized management and flexible operations.

Energy management for cloud data centers is further addressed in [24], which proposes an SDN-based dynamic energy method for real-time monitoring and control. A metaheuristic-driven sleep mode strategy for underutilized devices is presented in [25], while [26] introduces a traffic scheduling algorithm using a genetic approach to reduce energy in SDN-based data centers. An integer linear programming model for minimizing energy in SDN environments is proposed in [27]. Optical Burst Switching is leveraged in [28] to manage bursty traffic efficiently within SDN-aligned optical data centers. A fast, energy-efficient flow forwarding mechanism is detailed in [29], using ant colony optimization and priority scheduling.

A dynamic SDN-based path selection model for wide-area electricity markets is presented in [30], aiming to optimize communication costs while maintaining QoS. In [31], the authors explore energy-efficient strategies for IoT data center networks by leveraging traffic prediction and virtual scheduling, achieving savings between 2.5% and 7.8%. [32] proposes an intelligent system based on reinforcement learning and deep learning to ensure high QoE levels for multimedia services in Smart Home environments. An SDN-based priority forwarding strategy for IoT networks is introduced in [33], improving both energy efficiency and packet delivery performance. Additionally, [34] presents an SDN-enabled virtual machine allocation approach designed to address key IoT network challenges, including data management, security, and QoS.

Recent studies have also explored the application of machine learning techniques for improving decision-making and predictive performance in complex engineering systems, further highlighting the growing role of intelligent models in networked and data-driven environments [35–37]. Related SDN based studies have also considered optimization and control mechanisms in related contexts, including cost effective security oriented reconfiguration and dynamic resource management approaches [38,39]. Additional research has also investigated energy efficient resource management and intelligent computing mechanisms in cloud and distributed environments. For example, Yadav et al. studied energy efficient management of overloaded hosts in cloud data centers and reinforcement learning based task offloading strategies for edge enabled networks [40,41]. Energy-aware routing mechanisms for software-defined data center networks have also been investigated using segment routing techniques to optimize path selection and reduce network power consumption [42].

Overall, the reviewed literature shows that most energy-efficient networking approaches in SDN environments rely on heuristic routing strategies, optimization-based traffic engineering techniques, or device power management mechanisms. While these methods can reduce energy consumption, many of them depend on static policies or computationally expensive optimization procedures. In contrast, the approach proposed in this work integrates a lightweight deep learning decision module within the SDN routing process to dynamically select between energy-aware and bandwidth-aware paths while maintaining QoS requirements. Recent studies have also explored energy aware and heuristic routing strategies in SDN based environments, including approaches based on energy oriented path selection, heuristic optimization, and segment routing in software defined data center networks [19,25,26,29,40]. In this context, the contribution of the present work lies in the integration of a lightweight automatic decision mechanism into an SDN routing architecture for practical energy aware path selection.

## 3. Proposed architecture

In this section, we present an SDN-based network architecture designed to optimize power consumption while maintaining a specific level of service quality. Network traffic information, device states, and available resources are collected by one or more central nodes, referred to as SDN controllers. These controllers dynamically configure the switching and routing tables of network devices to establish a Guaranteed Minimum Power Consumption (GMPC) path for each data flow. The routing protocol proposed here uses power consumption as its primary metric to maximize energy savings.

Compared to other approaches, our method is suitable for networks with both high and low link utilization, does not require specialized hardware, maintains stability by avoiding interface shutdowns, operates independently of OSPF LSAs for network information, and can be applied to any network topology. The core contribution of this work is an energy-efficient routing algorithm that computes paths to reduce power consumption while delivering a quality of service comparable to that of OSPF, particularly in terms of bandwidth and delay.

### 3.1. Problem formulation

The problem addressed in this work can be formulated as the real-time selection of a network path that minimizes energy consumption while satisfying Quality of Service constraints in an SDN based data center network. More specifically, the routing decision is formulated as an optimization problem in which the selected path must minimize energy consumption while preserving acceptable Quality of Service conditions. Let $G = (V, E)$ represent the network topology, where $V$ denotes the set of nodes and $E$ the set of links. Let $P$ denote the set of candidate paths computed by the routing module. In our implementation, $P$ contains two paths: the energy-aware MPC path and the bandwidth-aware OSPF path. The deep learning decision module evaluates these candidate paths and selects the most suitable one according to the defined performance criteria.

For each candidate path $p \in P$, the routing decision is evaluated using a composite performance score defined as:

$$Score(p) = \alpha \cdot T(p) - \beta \cdot E(p) - \gamma \cdot L(p)$$

where $T(p)$ represents the throughput of path $p$, $E(p)$ denotes the energy consumption associated with the path, and $L(p)$ corresponds to the latency of the path. The coefficients $\alpha$, $\beta$, and $\gamma$ control the relative importance of throughput, energy efficiency, and latency in the routing decision. In this work, these coefficients are introduced as design weights to balance throughput, energy consumption, and latency in the composite score used for path evaluation. Their role is therefore to reflect the relative priority assigned to these criteria in the route selection process, rather than to define a separately optimized mathematical model.

The objective of the routing algorithm is therefore to select the path $p^*$ that maximizes the score:

$$p* = argmax_{p \in P} Score(p)$$

### 3.2. GMPC architecture

The proposed network architecture, shown in Fig. 1, is based on a modular design that includes three functional layers. The Physical Layer defines the role of each type of physical network device, including EPN (End Point Nodes), LPCA (Low Power Consumption Area), BN (Border Node), and IN (Intermediate Node). The Logical Layer defines the data structures and communication processes for the algorithms. Depending on the process of the Control Layer, it can include ESM (Energy-State Manager) and either the logical topology or the Path process. Finally, the Control Layer defines the routing algorithm and network protocol functions. Each layer takes into account energy considerations, available resources, and task management.

### 3.3. Physical topology

Fig. 2 shows the physical topology of the architecture, its components, and how they are related. All network devices, such as switches, routers, access points, firewalls, servers, and hosts are initially considered as generic nodes. The SDN Controller collects the network information needed for the smart algorithms to calculate the GMPC paths. At least one SDN Controller is required, running on a powerful server. Depending on the network requirements, additional SDN controllers can be added to share the same network information. Clients and servers that exchange user data, namely, the source and destination ends, are defined as EPNs. The set of network nodes managed by the SDN Controller establishes the LPCA. By default, before any data flow starts, all nodes in the LPCA are assigned to the IN role. All nodes must keep their local information updated in the SDN Controller. When a client requires connecting to a data center, the first node in the LPCA receiving the data flow becomes automatically and dynamically a BN. The BN sends the data flow information to the SDN Controller and waits for a GMPC to be built to proceed with the data packet transmission.

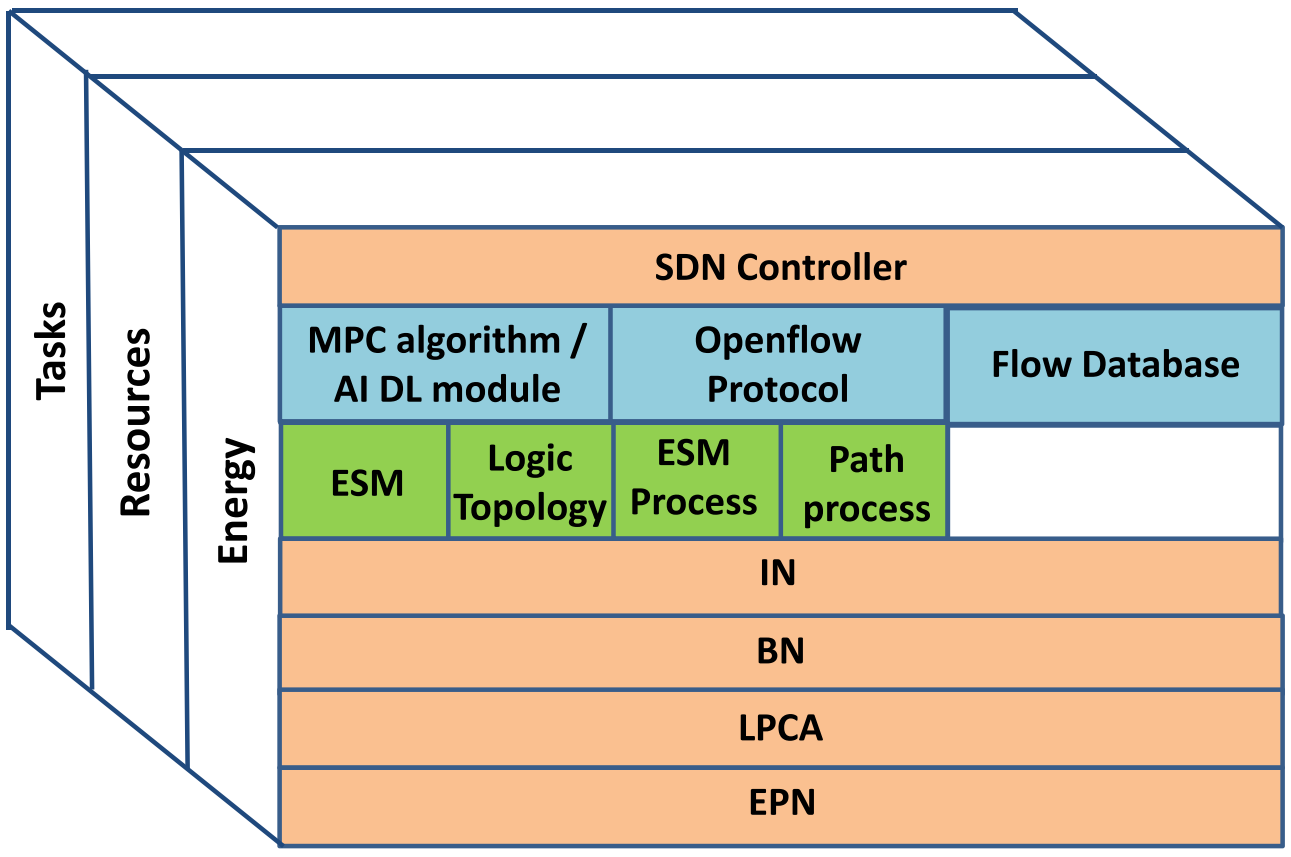

**Fig. 1.** GMPC proposed architecture.

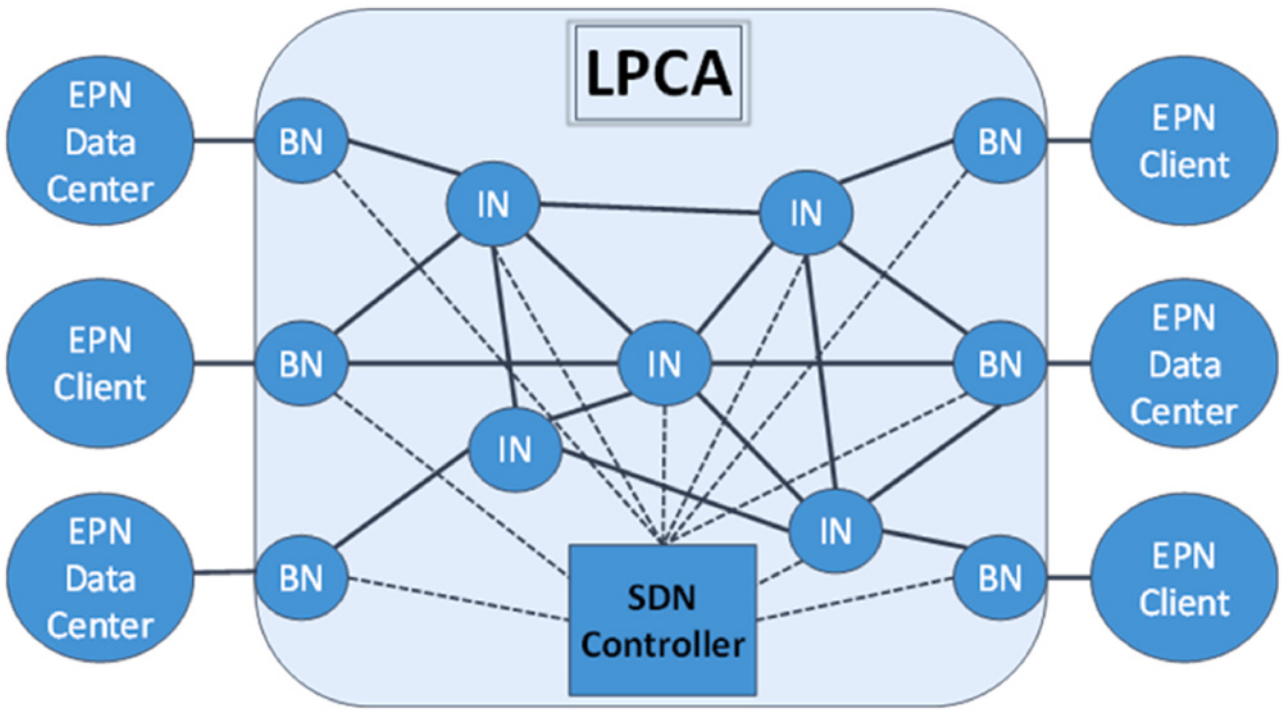

**Fig. 2.** Physical components and topology.

### *3.4. Logical layer*

The Logical Layer of the architecture defines the data structures used by the algorithms and the basic communication processes implemented by the network protocol in the Control Layer. The ESM object is a data structure that serves as a logical container to store information about the power consumption of each network device. A separate instance of the ESM object is generated individually in each network device inside the LPCA. The ESM collects dynamically the relevant information provided by the network device that can affect its power consumption. All ESM objects generated by each IN and BN are sent to the SDN Controller, where a Logical Topology will be built based on the ESM object's information. Because the ESM provides link-state information for each active interface in each LPCA node, the specific physical topology is extracted, and the receiving node becomes well-known in the SDN Controller. Based on the power consumption characteristics and the link bandwidth of each pair of neighbor nodes, a cost value will be assigned to each link.

Two main communication processes are defined in the Logical Layer: the Collect ESM and the Select GMPC Path processes. The Collect ESM process is performed between each node in the LPCA domain and the SDN Controller. When a network node starts with the IN role assigned, it generates the ESM object from its own local information and device configuration, and the Collect ESM process is started. This process transfers the generated ESM objects from the IN to the SDN Controller, and later updates the node information when there is a relevant change in the ESM object. Periodic acknowledge messages are scheduled to be sent to the SDN controller to detect and prevent any unexpected device error. Fig. 3 shows the messages exchanged by the Collect ESM process.

The MPC Init Request message asks a predefined SDN Controller in a static configuration for the most appropriate SDN Controller to associate. The SDN Controller replies with an MPC Init Reply message with the IP address of the selected SDN Controller. If it is the selected controller, then the IN sends an ESM Update message with the ESM data structure. If it is not the selected controller, then the IN resends an MPC Init request to the IP address of the new SDN Controller. The ESM Update message should be acknowledged by an ESM Update ACK sent by the selected SDN Controller. If there is a change in the ESM data structure, a new pair of ESM Update and ESM Update ACK will be exchanged between the IN and the SDN Controller. If there are no changes within a time interval T, the IN sends an ESM Keepalive message to confirm that the information in the ESM data structure is still valid.

Fig. 4 shows the messages exchanged by the Path Process. This process starts when the first packet for a new user data flow reaches a node in the LPCA and it becomes BN for this data flow. First, the BN sends a GMPC Request message to the SDN Controller with the data flow information. Second, the SDN Controller runs the GMPC routing algorithm to determine the best path from the BN to the destination address, the GMPC path. Then, the SDN Controller sends a GMPC Init message with a new routing or switching table entry to each network device in the GMPC path, including the BN, to establish the GMPC path. Finally, the SDN Controller sends an MPC DataStart message to the BN. Finally, the BN acknowledges the MPC DataStart message and starts switching packets to the next device in the GMPC path, following the information installed in its routing and switching tables from the SDN Controller.

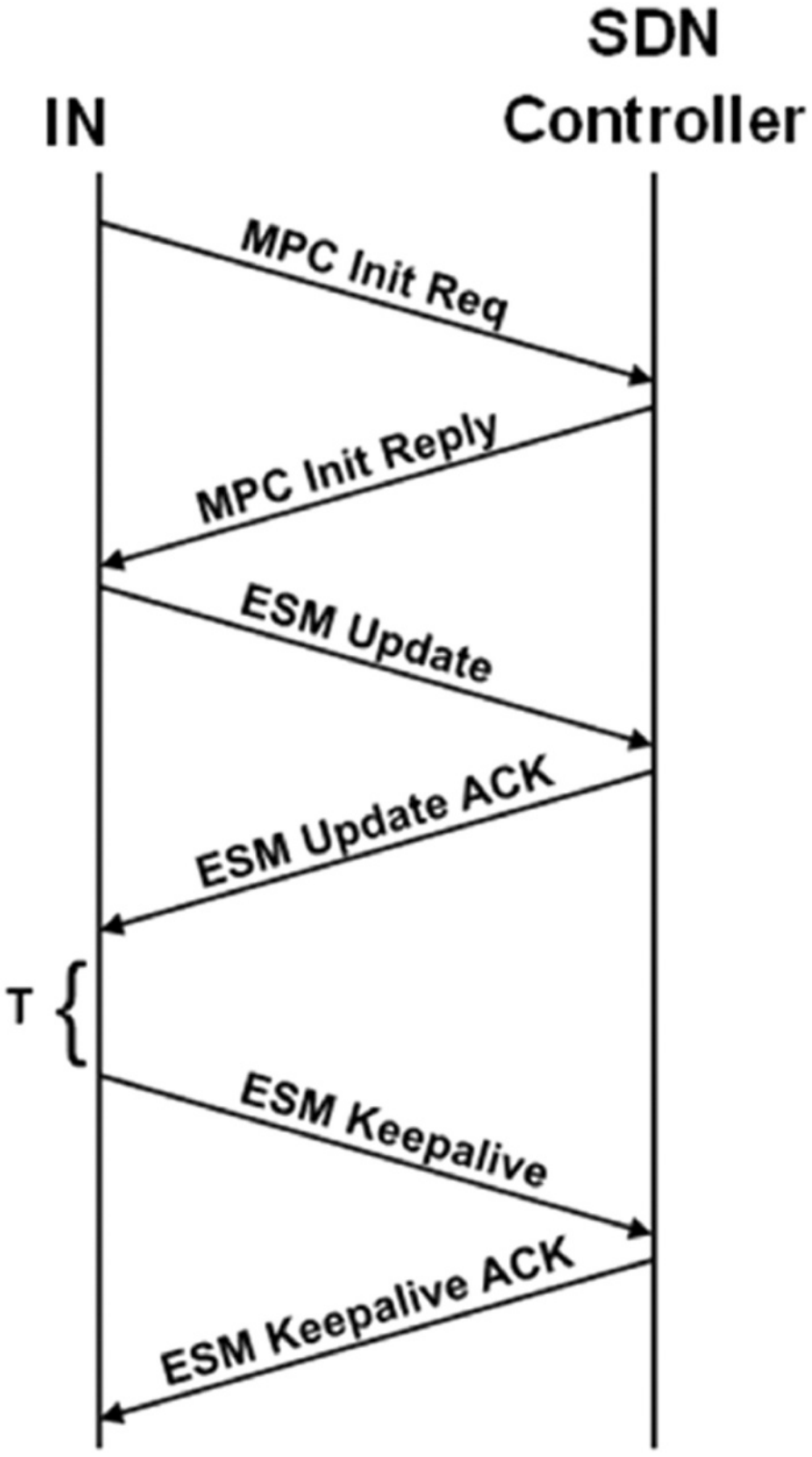

**Fig. 3.** Network message exchange processes: Collect ESM process.

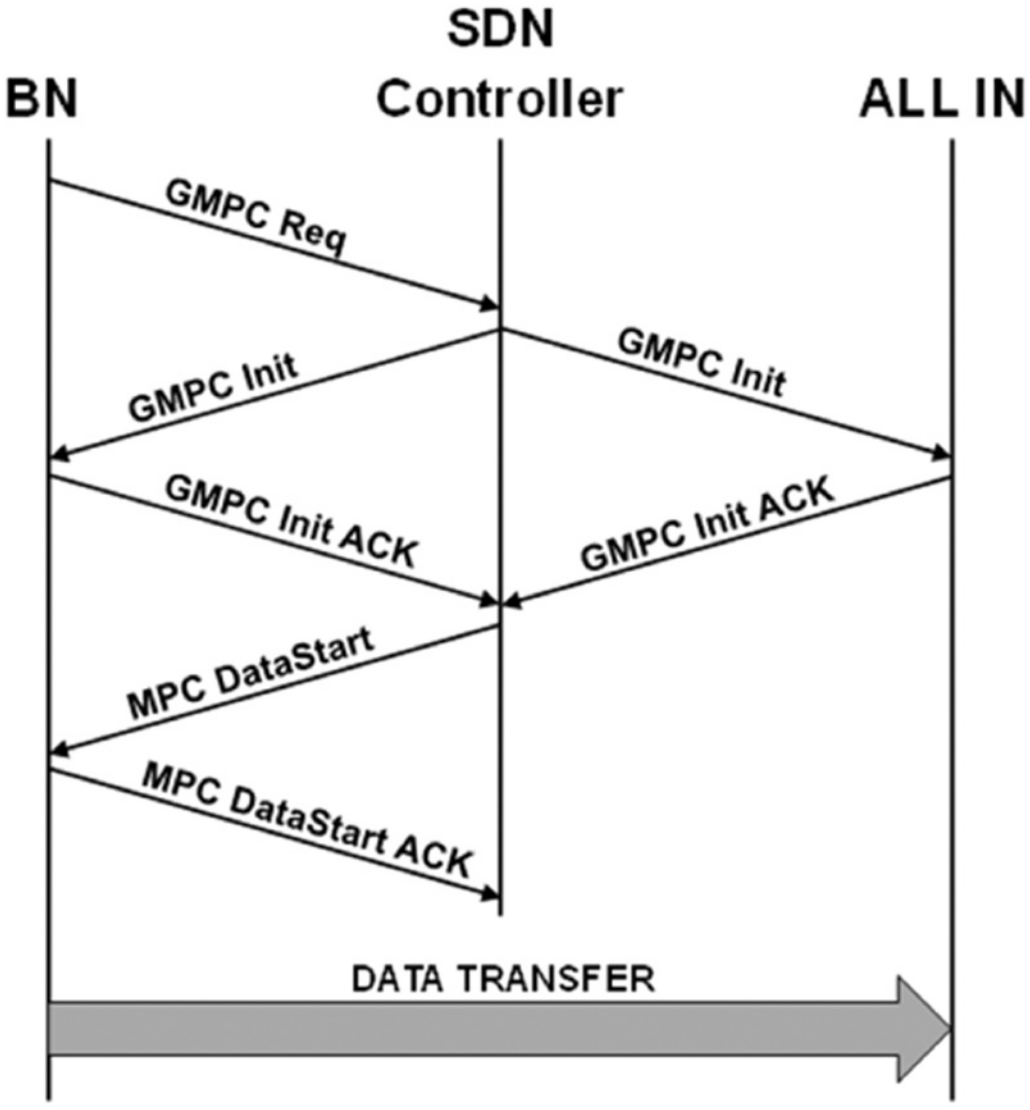

**Fig. 4.** Network message exchange processes: Select GMPC path process.

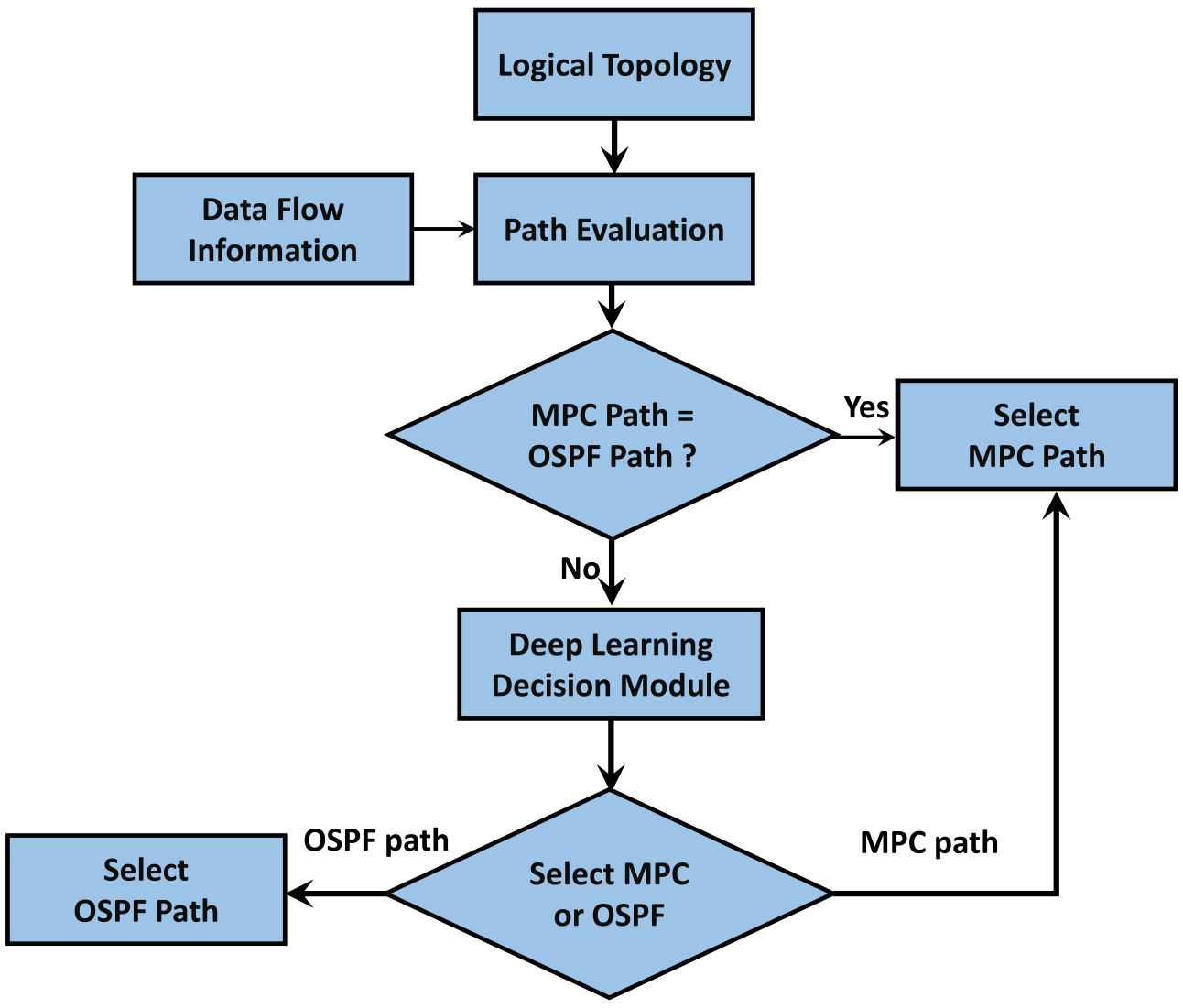

**Fig. 5.** GMPC algorithm.

### 3.5. Control layer

The Control Layer involves the decision algorithms and the communication protocol. There are three main components in this layer: the OpenFlow protocol, the Flow Database and the routing algorithm. Because the architecture is based on the SDN model, the OpenFlow network protocol is used to implement the network processes described in the Logical Layer. OpenFlow standard messages are used in the Select GMPC path process to modify the routing and switching table of the devices in the GMPC path. Additionally, an OpenFlow extension has been designed to implement the Collect ESM Process and to complete the Select GMPC path process.

The additional messages used to exchange energy state information represent a lightweight extension of the existing control communication and do not modify the core forwarding behavior of network devices. This supports practical compatibility with the SDN control architecture, although the present study does not include a quantitative overhead analysis of the additional control traffic or associated controller processing cost.

### 3.6. GMPC routing algorithm

The GMPC routing algorithm proposed in this work integrates a deep learning module to improve path selection based on dynamic network context. For each data flow, two candidate paths are computed: the Minimum Power Consumption (MPC) path and the standard OSPF path.

The MPC path is obtained by applying the Shortest Path First (SPF) algorithm using a power-aware cost function, denoted as CMPC=fMPC (ESM), which considers the energy consumption characteristics of the links based on Energy State Manager (ESM) data. In parallel, the OSPF path is computed using SPF with a cost function based on link bandwidth, $C_{OSPF}=f_{OSPF}(BW)$.

**Algorithm 1.** summarizes the routing decision process executed by the GMPC method. For each flow request, the controller computes the MPC and OSPF candidate paths, extracts the corresponding input features, builds the input vector for the neural model, and then selects the final route according to the model output.

Deep Learning-Based Path Selection

The GMPC algorithm is based on deep learning, using a trained neural network to select the most appropriate path—either MPC or OSPF—according to current network conditions and learned behavior. The decision process is illustrated in Fig. 5.

**Algorithm 1.** GMPC Routing Algorithm

Input: Network topology G(V,E), source node s, destination node d
Output: Selected routing path p*

1: Compute MPC path between s and d
2: Compute OSPF path between s and d
3: Define candidate paths P = {pMPC, pOSPF}
4: Collect the input features associated with both candidate paths
5: Build the feature vector for the neural model
6: Run the neural decision module
7: Select MPC or OSPF according to the model output
8: Install routing rules in the SDN controller

The output of the neural decision module is a binary routing decision that determines whether the final path corresponds to the MPC candidate or to the OSPF candidate.

Fig. 6 shows the internal architecture of the neural model, which consists of an input layer with eight features, two hidden layers, and an output layer. The first hidden layer contains eight neurons, corresponding to the dimensionality of the input vector, allowing the model to initially process each input feature independently. The second hidden layer reduces this to four neurons, serving as a feature abstraction stage that captures non-linear combinations and interactions among the inputs. Finally, a single output neuron with a sigmoid activation function produces a binary decision, indicating the selected path (MPC or OSPF). This architecture provides a balance between expressive capacity and computational simplicity, suitable for real-time SDN controller operation.

This neural architecture enables the GMPC algorithm to adapt to complex and dynamic network conditions, improving routing decisions based on real-time data rather than fixed rules. The data-driven approach enhances decision quality in heterogeneous environments, where traditional routing metrics may fail to capture transient variations in traffic, energy availability, or service requirements.

Model Inputs and Learning Criteria

To support its routing decision, the deep learning model receives a set of input features that characterize the current state of the network and the candidate paths. These are shown in Table 1.

The model is trained using supervised learning. Each training sample consists of these input features and a label indicating the optimal path (MPC or OSPF). This label is derived from a composite performance score calculated through simulation-based evaluation, such as:

Score path = $\alpha$·Throughput - $\beta$·Energy Consumption - $\gamma$·Latency

Where $\alpha$, $\beta$, and $\gamma$ are weighting coefficients that reflect the priorities of the network operator.

In the present study, these coefficients are used to define the composite score employed for training label generation, so that the selected path reflects the intended balance between Quality of Service performance and energy consumption. A systematic sensitivity analysis of these coefficients is not included in the present study.

For each candidate pair of routes, the performance score is computed, and the path with the higher score is used as the training label. This allows the model to learn associations between network states and optimal routing decisions.

The deep learning model does not discover new routes by itself, but only selects between precomputed candidate paths. In the present implementation, the decision is based on two alternatives, namely the MPC-based path and the standard OSPF path. This keeps the automatic decision process simple, lightweight, and suitable for real-time operation within the SDN controller, although it restricts the decision scope to this predefined set of routing alternatives.

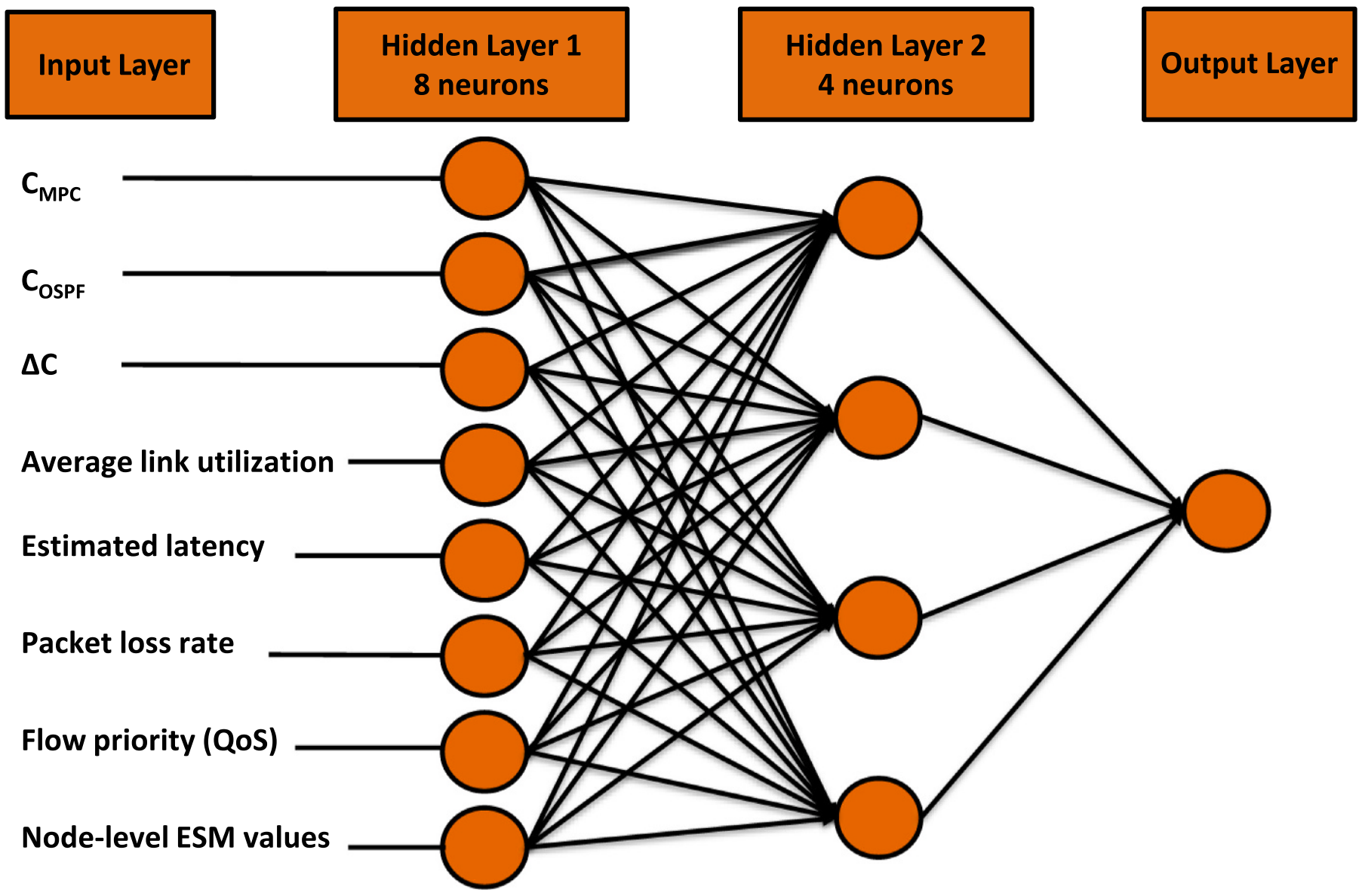

**Fig. 6.** GMPC neural network.

**Table 1**
Input features for the deep learning decision module.

| Feature | Description |
| --- | --- |
| $C_{MPC}$ | Total energy-aware cost of the MPC path |
| $C_{OSPF}$ | Total bandwidth-aware cost of the OSPF path |
| $\Delta C$ | $C_{MPC}$ - $C_{OSPF}$ |
| Average link utilization | Mean link utilization across each path |
| Estimated latency | Delay predictions per path (if available) |
| Packet loss rate | Estimated packet loss or congestion signals |
| Flow priority (QoS) | Traffic class or urgency level |
| Node-level ESM values | Current energy consumption or battery level per device |

### *3.7. Model architecture*

A feedforward neural network of moderate complexity is used, specifically a multi-layer perceptron (MLP) with two hidden layers, as shown in Fig. 6. The first hidden layer contains 8 neurons, and the second contains 4 neurons. The output layer consists of a single neuron with a sigmoid activation function, which produces a binary decision:

$$Output = \begin{cases} 1 & Select\ MPC\ path \\ 0 & Select\ OSPF\ path \end{cases} \tag{1}$$

This architecture balances model complexity and training efficiency. It is capable of capturing non-linear relationships between inputs while avoiding excessive overfitting. Each instance used for training includes the full input feature set and a label derived from simulated performance scores.

Since the model makes a binary decision between only two precomputed candidate paths (MPC and OSPF) and uses a compact neural architecture with a limited number of parameters, the compact size of the neural model, together with the use of validation data and early stopping, helps reduce the risk of overfitting. The dataset was also divided into training, validation, and testing subsets to monitor generalization performance during training.

### *3.8. Training dataset generation*

The supervised dataset used to train the deep learning decision module was generated using controlled network simulations designed to represent a variety of traffic and topology conditions. A total of 200 network scenarios were produced using the mesh topology model, varying traffic conditions and network configurations. For each scenario, multiple flow requests were evaluated, resulting in a dataset of 2000 labeled routing decision samples. Each sample corresponds to a flow request characterized by the input features listed in Table 1, and the label indicates the selected route (MPC or OSPF) derived from the composite performance score defined earlier. To support model development and evaluation, the dataset was randomly divided into training (70%), validation (15%), and testing (15%) subsets. Since the objective of the neural component in this work is to provide lightweight automatic path selection rather than an extensive machine learning study, the manuscript does not further analyze possible similarities between traffic patterns across these subsets. A more detailed characterization of the relationships between subsets is left for future work.

The evaluation across multiple simulation scenarios also provides repeated observations of the routing decisions under varying network conditions, helping to evaluate the robustness of the model. The dataset used in this study supports the evaluation of the proposed automatic path selection mechanism under the considered network conditions, although broader generalization across highly dynamic data center traffic scenarios would require a larger and more diverse dataset.

### *3.9. Model training and hyperparameters*

The neural network was trained using the Adam optimizer and binary cross entropy loss for up to 50 epochs, with early stopping based on validation loss. The hyperparameter configuration was selected empirically during model development to obtain stable convergence with low computational overhead. Since the neural component is used here as a lightweight automatic decision mechanism within the routing architecture, the present study does not include a more exhaustive record of all hyperparameter values.

Because the model performs a binary decision between two precomputed candidate paths and uses a compact neural architecture, its computational complexity remains low, which supports efficient execution within the SDN controller during real time routing decisions. In the present study, the neural component is intended as a lightweight automatic decision mechanism within the routing architecture, so the analysis is focused on its role in automatic path selection rather than on an extensive characterization of training dynamics.

## 4. Validation

This section evaluates the proposed GMPC method against standard OSPF routing in both simulated and real network environments, with the comparison focused on energy consumption and the preservation of acceptable Quality of Service conditions.

First, we conducted simulations using a generic mesh-based topology. Traffic was generated from a client node to a server node, and energy consumption under our routing algorithm was compared to that of the standard OSPF protocol, which was selected as the baseline because it is one of the most widely deployed routing protocols in IP networks and is commonly used as a reference in studies evaluating energy-aware routing mechanisms. This comparison provides a practical reference against a widely used routing baseline within the scope of the present evaluation. The results showed that our method achieved approximately 7% energy savings compared to OSPF.

Subsequently, we tested the method on a real network with a ring topology. Multiple experiments were performed, sending traffic between various client–server pairs, and comparing energy consumption across methods. In some cases, the proposed algorithm selected paths with more intermediate routers than OSPF, yet still resulted in lower overall power consumption. On average, our approach achieved energy savings of nearly 5%.

Overall, the results show that the proposed GMPC method consistently achieves lower energy consumption than standard OSPF, while maintaining acceptable Quality of Service levels across the evaluated scenarios.

In addition, the practical relevance of the proposed method is supported by its validation in a real campus network environment, where actual power consumption measurements were used.

### 4.1. Validation using simulation

The validation of the proposed architecture through network simulation was conducted using a generic mesh topology composed of $n \times n$ routers. Two types of routers were modeled based on the specifications and power consumption profiles of real devices. The first type, represented with a solid texture in Fig. 7, corresponds to a Cisco Catalyst 6500 Series with 2 × 48-port Gigabit Ethernet cards, consuming 897.8 W. The second type, depicted with a dotted texture, represents a similar device equipped with 8 × 48-port cards, with a power consumption of 1583.2 W.

The simulated network also included several clients (CX), servers (SX), and an SDN controller located in the LPCA. Each router type had a different ESM profile, which influenced the energy-aware link cost $C_{MPC}$. When applying the $f_{MPC}$ (ESM) function, the resulting cost values were 4 for the first router type and 7 for the second, after rounding for simplicity.

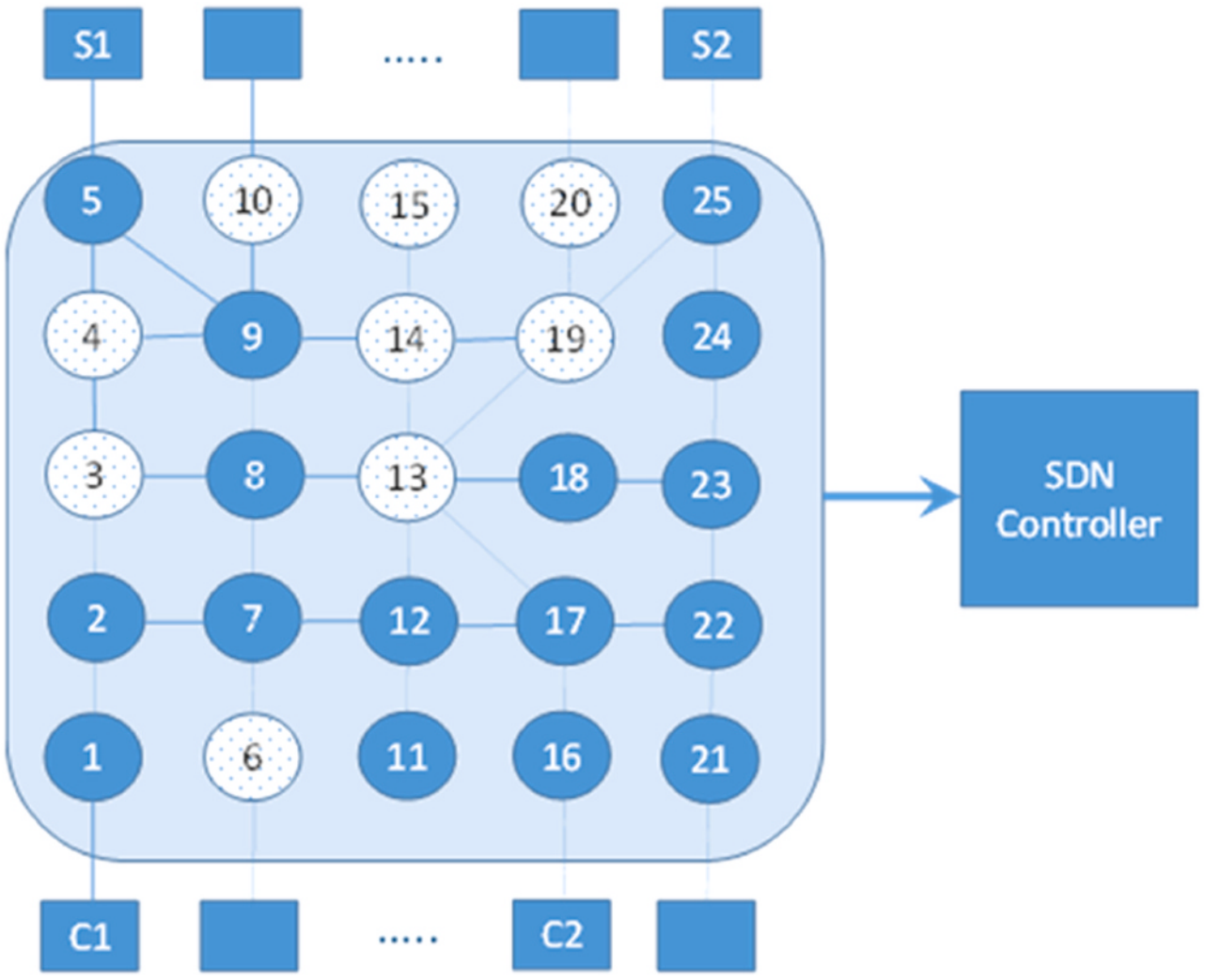

**Fig. 7.** Network simulation topology.

For the purposes of comparison, OSPF link costs $C_{OSPF}$ were set uniformly to 1 for all links, corresponding to a 1 Gbps bandwidth. The reference bandwidth for $C_{OSPF}$ calculation was also fixed at 1 Gbps. The simulated workload was defined by varying traffic rates and packet sizes.

Fig. 7 shows the simulated network topology used for the validation. Three representative tests were conducted to compare the routing decisions and energy consumption of the GMPC algorithm (with deep learning path selection) versus standard OSPF.

- Test 1: Client C1 transmitted data to server S1. The neural network model selected the MPC path, which followed nodes 1 → 2 → 7 → 8 → 9 → 5. Although this path included more hops than the OSPF route (1 → 2 → 3 → 4 → 5), the total power consumption was lower. The result was a 7.7% reduction in energy usage compared to OSPF.

- Test 2: Client C2 transmitted to server S2. The neural model chose the MPC path through nodes 16 → 17 → 18 → 23 → 24 → 25 (or an equivalent alternative path), which again consumed less power than the OSPF route through 16 → 12 → 13 → 19 → 25, resulting in 17.2% energy savings.

- Test 3: A transmission was initiated from client C1 to server S2. While OSPF used two load-balanced paths with a total cost of 7 and energy metrics of 34 and 37, the GMPC model selected the MPC path with a cost of 34, resulting in an average savings of 4.2%.

Across a set of 200 simulation scenarios with varied client-server pairs and different topological configurations, the GMPC approach consistently selected energy-efficient paths. Across the evaluated scenarios, the GMPC approach achieved an average 6.8% reduction in power consumption compared to OSPF, with observed savings ranging from approximately 4–17% depending on the scenario, while maintaining the required quality of service (QoS) constraints. These average values were obtained from multiple simulation scenarios and repeated tests under different traffic and topology conditions, although the present study does not include a more detailed statistical characterization of the variability of the observed gains. These results indicate that the advantage of the proposed method over OSPF is not limited to a single test case, but remains observable across multiple traffic conditions and topology configurations.

### 4.2. Validation using a real network

To further validate the proposed method, additional experiments were conducted on a real campus network with a ring topology, as illustrated in Fig. 8. This experimental setting allows the proposed approach to be assessed under operational conditions representative of a real deployment scenario. The routers in this network correspond to the same commercial modular chassis used in the simulation but differ in configuration and hardware setup.

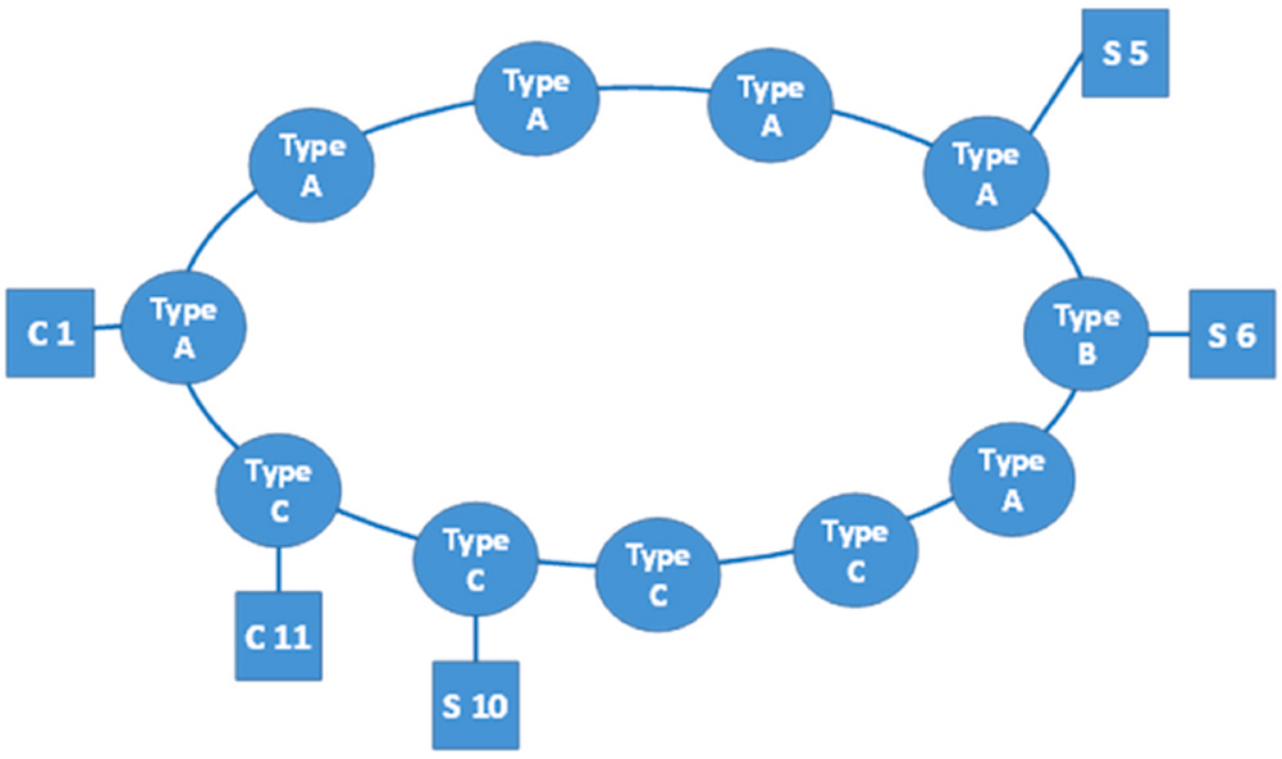

**Fig. 8.** Real network topology.

Three types of routers were deployed, each with a different ESM value depending on its hardware configuration. Type A: 4 × 48-port Gigabit Ethernet cards, assigned an ESM value of 5; Type B: 2 × 48-port cards, with an ESM value of 4; and Type C: 1 × 48-port card, with an ESM value of 3.

These values were rounded for simplicity and used to compute the energy-aware cost function $C_{MPC}$. As in the simulation, the experiments involved generating traffic flows between clients and servers, and comparing the energy consumption of the GMPC method against standard OSPF. Actual power usage was measured on the production network.

Fig. 9 summarizes the results of three representative test cases. In test 1, corresponding to the transmission from client C1 to server S6, OSPF selected a path with a $C_{OSPF}$ of 6 and $C_{MPC}$ of 29, while the GMPC algorithm selected a path with a $C_{OSPF}$ of 7 and $C_{MPC}$ of 26, resulting in a power saving of 10.3%. In test 2 (C1 to S10), both algorithms selected the same route, yielding no energy savings. In test 3 (C11 to S5), the GMPC method achieved a power saving of 7.1%. Across all three cases, the average energy reduction was 4.8%. As expected, the mesh topology used in simulation offered greater potential for savings compared to the ring topology due to increased path diversity. In larger and more complex production data center topologies, where a greater number of routing alternatives is typically available, the proposed method would be expected to benefit from this higher path diversity in a similar way. At the same time, additional validation in such environments would be needed to assess the robustness of the approach under more heterogeneous traffic conditions and more complex controller decision scenarios. This comparative behavior is consistent with the larger path diversity available in the simulated mesh topology, which provides more opportunities for energy aware path selection than the real ring based network. Nevertheless, even in the real network setting, the GMPC algorithm achieved consistent energy reductions while maintaining QoS within acceptable thresholds. These results confirm that the proposed method also provides measurable energy savings in a real network environment, even when the available path diversity is more limited than in the simulated topology.

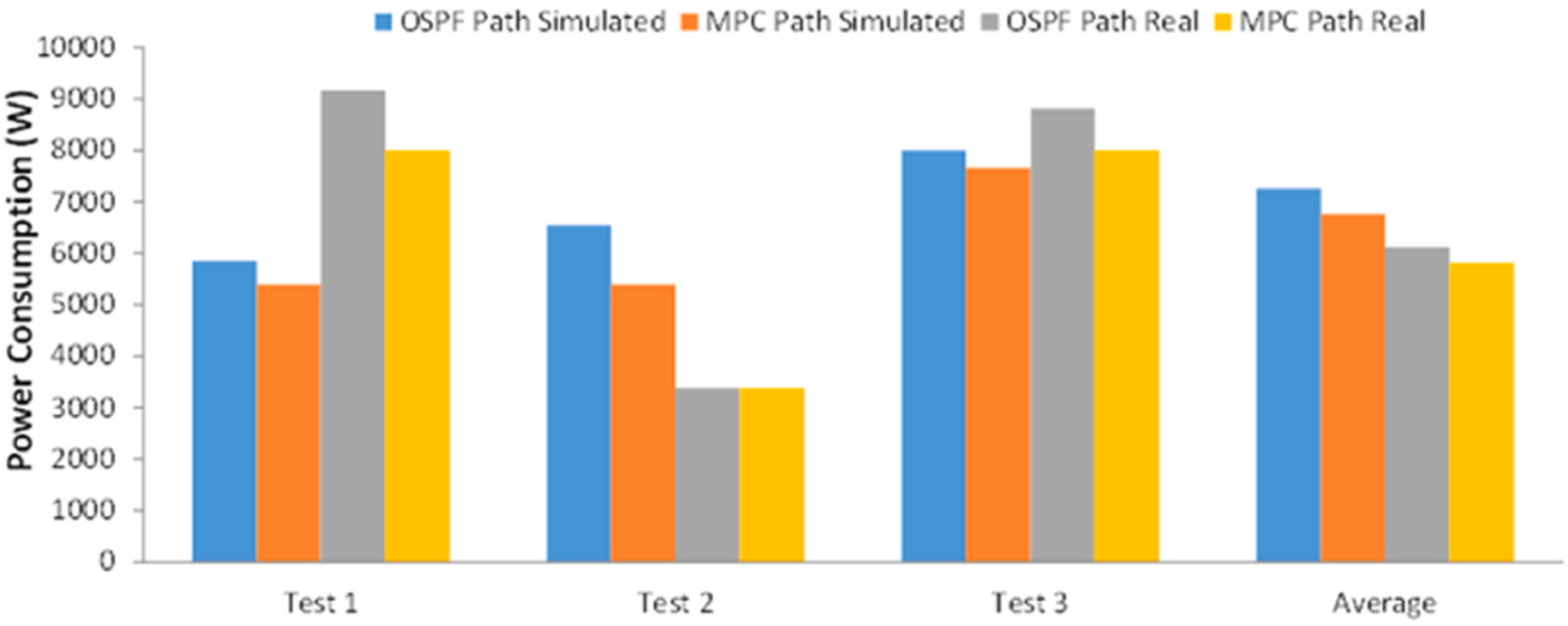

**Fig. 9.** Validation results for simulated and real network.

### *4.3. Network simulation under heavy traffic load*

In the following three tests, high-rate traffic was transmitted from client C1 to server S1 (test 4), from client C2 to server S2 (test 5), and from client C1 to server S2 (test 6). Each traffic flow consisted of 65,000 packets per second, equivalent to 789 Mbps, sustained for a duration of 240 s. Due to the high packet rate, the simulation considered additional energy costs per bit associated with electronic transmission, output buffering, electronic reception, and encoding/decoding processes [43].

Fig. 10 presents the power consumption results for both OSPF and MPC-based path selections under these conditions. In test 4, the GMPC algorithm achieved a power saving of 395 W, representing a 6.3% reduction. In test 5, the saving reached 1080 W, corresponding to 15.6%, and in test 6, a saving of 190 W was recorded, equal to 2.2%.

In all three cases, the path selected by the GMPC algorithm included more routers than the one selected by OSPF. In practice, low-power routers tend to consume less energy per bit; however, for simplicity, the simulation assumed a uniform per-bit energy cost across all router types. This assumption leads to a slight overestimation of the energy consumed along MPC paths. Despite this conservative simplification, the MPC-selected routes consistently consumed less total energy than their OSPF counterparts. This result further supports the comparative advantage of the proposed method over standard OSPF under high traffic conditions.

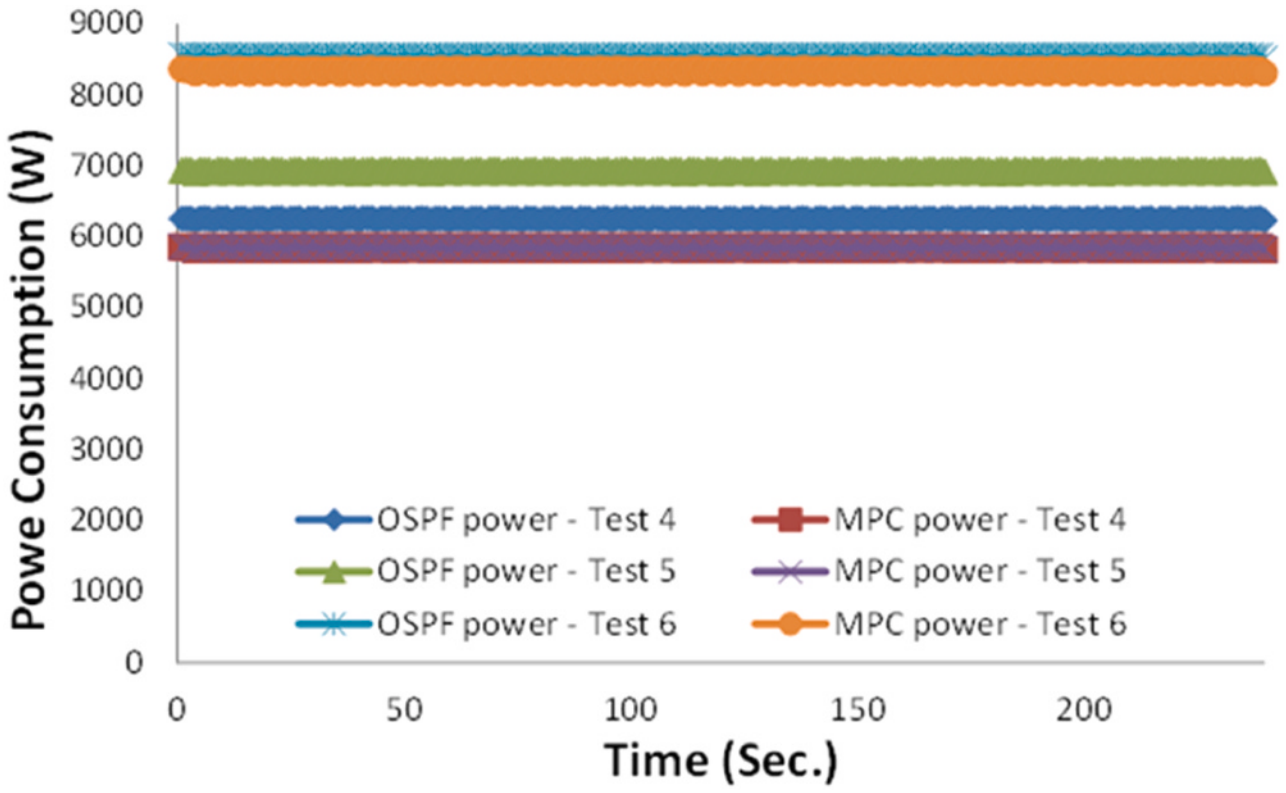

**Fig. 10.** Network simulation under heavy traffic load.

### *4.4. Real network validation under heavy traffic load*

To further evaluate the performance of the proposed method, three additional tests were conducted on a real network under high traffic load conditions. Traffic was transmitted from client C1 to server S6 (test 7), from client C1 to server S10 (test 8), and from client C11 to server S5 (test 9). These scenarios mirrored the setup used in the simulation-based tests, allowing for direct comparison between real and simulated environments.

In this real world setting, the paths selected by the GMPC algorithm generally included a higher number of routers than those selected by OSPF, except in test 8, where both methods chose a route with three intermediate nodes. Despite the greater number of hops in most MPC-selected paths, the total power consumption remained lower than that of the corresponding OSPF routes.

In certain cases, such as test 8, the paths selected by both algorithms were identical, resulting in equal energy consumption. However, in general, the GMPC method selected more energy-efficient routes. For example, in test 7 (Fig. 11), the GMPC path resulted in a power saving of 1080 W, corresponding to 11.2%. Similarly, in test 9, the energy saving reached 738 W, representing an 8.0% reduction.

These results confirm that the proposed approach achieves consistent energy savings even under high load conditions in real world networks, aligning closely with the results observed in simulation scenarios.

This comparative trend reinforces the robustness of the proposed method with respect to standard OSPF in both simulated and real operating conditions. These results indicate that the proposed approach remains applicable under high traffic conditions representative of real network operation.

Overall, the simulation and real network results demonstrate that the proposed GMPC method consistently improves energy efficiency with respect to standard OSPF under both normal and high traffic conditions, while maintaining acceptable QoS levels.

In this study, QoS is evaluated through throughput and latency as captured by the performance assessment. While these indicators support the evaluation of routing performance under the considered conditions, additional metrics such as jitter and packet loss would provide a more complete QoS characterization.

## 5. Scalability and deployment considerations

The proposed GMPC routing algorithm is designed to operate efficiently within the SDN controller environment. The neural decision module is intentionally lightweight, consisting of a small feedforward network with two hidden layers (8 and 4 neurons) and a single output node. Because the model evaluates only two precomputed candidate paths (MPC and OSPF) inference requires minimal computation and introduces negligible additional latency.

In large-scale deployments with many concurrent flows, the SDN controller can evaluate routing decisions sequentially or in batches without significant processing overhead, as the neural model performs only binary classification. This design ensures that the proposed approach remains compatible with real-time network management requirements.

The present evaluation does not include a quantitative scalability analysis, as the scalability discussion in this work is focused on a lightweight decision mechanism intended to support real time operation within the SDN controller.

In practical deployments, the proposed method depends on the availability and quality of the Energy State Manager information collected from network devices. If this information is noisy, delayed, incomplete, or inaccurate, the path selection process may rely on an imperfect view of the current network state, which can reduce the accuracy of the routing decision and, consequently, the achievable energy savings. However, since the mechanism selects between precomputed routing alternatives within the SDN controller, these information imperfections are expected to affect decision quality rather than the basic operation of the routing process itself. These characteristics support the practical applicability of the proposed method in SDN environments where routing decisions must be updated dynamically without compromising basic network operability.

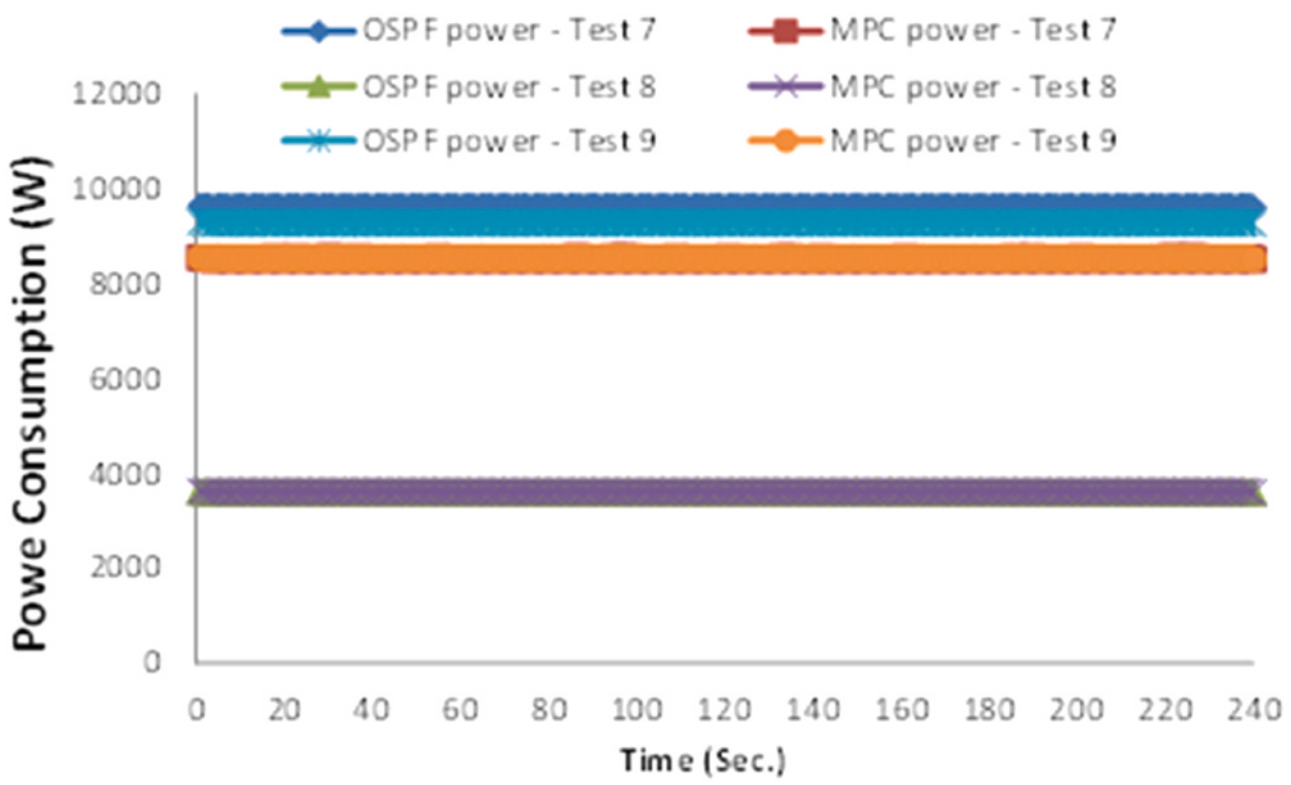

**Fig. 11.** Real network under heavy traffic load.

## 6. Conclusion

In this paper, we presented a novel method for reducing energy consumption in network devices that interconnect data centers. The proposed solution introduces an energy-aware routing protocol enhanced by a deep learning module, which enables adaptive path selection based on real-time network conditions. The architecture leverages centralized SDN control to collect state information and apply data-driven decisions, improving both energy efficiency and routing performance. The practical relevance of the proposed method is also supported by its validation in a real network environment, where measurable energy savings were observed under both normal and high traffic conditions.

We described the complete system design, including its layered architecture, communication mechanisms, and the integration of a neural decision module based on a multi-layer perceptron. This component replaces static threshold logic and allows the algorithm to learn from past scenarios, generalizing to dynamic and heterogeneous environments.

Validation was carried out through both simulation and real world experimentation. In simulated mesh topologies, energy savings of up to 7% were observed, while in real networks with ring topologies, the method achieved close to 5% savings. Although the path diversity is lower in ring configurations, the results confirm that the neural-enhanced GMPC algorithm delivers consistent energy reductions without compromising quality of service.

The findings of this study have relevant practical implications for the design and management of SDN based data center networks. In particular, the results indicate that adaptive routing decisions supported by a lightweight neural decision module can improve energy efficiency without requiring complex optimization procedures or specialized forwarding hardware. In addition, the proposed approach shows that intelligent decision support mechanisms can be integrated into SDN controllers to improve network operation under dynamic traffic conditions while maintaining acceptable Quality of Service levels.

This study focuses on the selection between two precomputed candidate paths, namely MPC and OSPF, which keeps the routing decision process efficient and suitable for real-time operation. In addition, the experimental validation was carried out on representative simulated and real network topologies, providing evidence of the behavior of the proposed method under different conditions. The dataset used in the present study is limited in size and diversity, and further validation on broader traffic scenarios would help assess the robustness of the proposed approach under more heterogeneous data center conditions. The present QoS evaluation is mainly based on throughput and latency, while additional indicators such as jitter and a more detailed packet loss analysis may be considered in future work.

Future work will focus on extending the input features used by the neural model, incorporating additional network and device-level metrics into the ESM framework. We also plan to address fault tolerance and load balancing strategies, and to validate the solution at scale in wide-area, production-grade networks.

## Author contribution

All authors have worked and contributed equally to the paper.

## CRediT authorship contribution statement

**Oscar Romero:** Writing – original draft, Validation, Methodology, Investigation, Formal analysis, Data curation. **Jaime Lloret:** Writing – original draft, Visualization, Methodology, Investigation, Conceptualization. **Antonio Leon:** Writing – original draft, Visualization, Supervision, Investigation.

## Declaration of Competing Interest

Authors declare no conflict of interest.

## Data availability

Data will be made available on request.

## References

[1] S. Andrade-Morelli, et al., Towards green networks using optimized network devices configurations, Green. Netw. Commun. (2013) 355–374.

[2] F. Kaup, S. Melnikowitsch, D. Hausheer, Measuring and Modeling the Power Consumption of OpenFlow Switches, IEEE International Conference on Network and Service Management (CNSM), 2014, pp. 181–186, 17-21.

[3] J. Galán-Giménez, et al., Joint energy efficiency and load balancing optimization in hybrid IP/SDN networks, Ann. Telecom 78 (2023) 13–31.

[4] J. Tao, Research on SDN-based dynamic management of energy consumption of cloud data center, Adv. Inf. Manag. Commun. Electron. Autom. Control Conf. (IMCEC) (2021) 1266–1270.

[5] P. Andras, A. Csaba, Energy savings in SDN networks, Gradus 8 (1) (2021) 205–210.

[6] J.M. Jimenez, O. Romero, J. Lloret, J.R. Diaz, Energy savings consumption on public wireless networks by SDN management, Mob. Netw. Appl. 24 (2) (2019) 667–677.

[7] F. Giroire, J. Moulierac, T.K. Phan, Optimizing rule placement in software-defined networks for energy-aware routing, IEEE Glob. Commun. Conf. (2014) 2523–2529.

[8] X. Yang, R. Chai, L. Huang, L. Zhang, C. Mei, Joint Network function deployment and route selection for energy consumption optimization in SDN, Int. Conf. Wirel. Commun. Signal Process. (WCSP) (2020) 625–630.

[9] D.B. Rawat, C. Bajracharya, Software defined networking for reducing energy consumption and carbon emission, SoutheastCon 3 (2016) 1–2.

[10] M. Zhang, C. Yi, B. Liu, B. Zhang, GreenTE: power-aware traffic engineering, Int. Conf. Netw. Protoc. (INCP) (2010) 5–8.

[11] J. Ma, J. Wang, D. Li, A routing strategy for power communication networks based on SDN architecture, Adv. Inf. Technol. Electron. Autom. Control Conf. (IAEAC) (2019) 1361–1364.

[12] S. Subbiah, V. Perumal, Energy-aware network resource allocation in SDN, Int. Conf. Wirel. Commun. Signal Process. Netw. (WiSPNET) (2016) 2071–2075.

[13] V. Arrigoni, M. Finelli, F. Trombetti, N. Bartolini, Minimizing power consumption in SDNs: measurements and optimization, Int. Conf. Netw. Softwarization (NetSoft) (2024) 277–285.

[14] S. Sharma, R.P. Mahapatra, M. Kapil, D. Seth, Machine learning driven load balancing in software defined networks: recent progress and emerging challenges, Int. Conf. Adv. Key Chall. Green. Energy Comput. (AKGEC (2024) 1–7.

[15] M.N. Pathan, et al., Priority based energy and load aware routing algorithms for SDN enabled data center network, Comput. Netw. 2024 (240) (2024) 110166.

[16] P. Boryło, et al., SDNRoute: proactive routing optimization in software defined networks, Comput. Commun. 226 (2024) 104–118.

[17] J.A. Brito-Collantes, et al., Energy-aware edge infrastructure traffic management using SDN, Sensors 25 (1) (2025) 186.

[18] B.G. Assefa, Özkasap Ö. RESDN: A Novel Metric and Method for Energy Efficient Routing in Software Defined Networks, IEEE Trans. Netw. Serv. Manag. 17 (2) (2020) 736–749.

[19] A.Z. Ibrahim, F. Hashim, A. Sali, N.K. Noordin, S.M.E. Fadul, A multi-objective routing mechanism for energy management optimization in SDN multi-control architecture, IEEE Access 10 (2022) 20312–20327.

[20] S. Pang, D. Zeng, X. Chen, Research on SDN-based data center network traffic management and optimization, Int. Conf. Power Electron. Comput. Appl. (ICPECA) (2022) 600–604.

[21] B.B. Dash, R. Satapathy, S.S. Patra, Energy efficient SDN-assisted routing scheme in cloud data center, Int. Conf. Vis. Towards Emerg. Trends Commun. Netw. Technol. (ViTECoN) (2023) 1–5.

[22] S. Mustafa, K. Bilal, S. Malik, S. Madani, SLA-aware energy efficient resource management for cloud environments, IEEE Access 6 (2018) 15004–15020.

[23] T. Jing, L. Shidong, L. Chuan, B. Xiande, Z. Gang, A SDN-based wired/wireless hybrid network architecture of cloud data center, Inf. Technol.Netw.Electron. Autom. Control Conf. (ITNEC) (2021) 232–236.

[24] J. Tao, Research on SDN-based dynamic management of energy consumption of cloud data center, Adv. Inf. Manag. Commun. Electron. Autom. Control Conf. (IMCEC) (2021) 1266–1270.

[25] S. Fawzi, N.M. Din, A Mininet emulation study for SDN fat tree data center sleep mode routing algorithms, Edelweiss Appl. Sci. Technol. 8 (6) (2024) 8956–8967.

[26] B. Ningzhuo, L. Honghui, F. Xueliang, Energy-efficient traffic schedulingC mechanism based on improved genetic algorithm, U. P. B. Sci. Bull. Ser. C. 86 (4) (2024).

[27] N. Tahi, E. Soro, P. Brou, O. Asseu, Optimising energy consumption in SD-DCN networks (Software Defined-Data Center Network), Open J. Appl. Sci. 14 (2024) 2223–2235.

[28] S. Riadi, A SDN-Controlled High-Performance Optical Network for Datacenters, IFIP/IEEE International Conference on Performance Evaluation and Modeling in Wired and Wireless Networks (PEMWN, 2024, pp. 1–6.

[29] R. Chaudhary, N. Kumar, EnFlow: an energy-efficient fast flow forwarding scheme for software-defined networks, IEEE Trans. Intell. Transp. Syst. 22 (8) (2021) 5293–5309.

[30] B. Luan, Z. Xu, L. Li, J. Wu, Cost-effective dynamic path selection method for wide-area electricity market, Chin. Control Conf. (2024) 1854–1859.

[31] C. Cheng, J. Dou, Z. Zheng, Energy-efficient SDN for internet of things in smart city, Internet Things Cyber-Phys. Syst. 2 (2022) 145–158.

[32] A. Rego, P.L. González, J.M. Giménez, J. Lloret, Artificial intelligent system for multimedia services in smart home environments, Clust. Comput. 25 (2022) 2085–2105.

[33] A. Tariq, R.A. Rehman, B.S. Kim, Energy efficient priority aware forwarding in SDN enabled named data internet of things, Int. Conf. Electron. Inf. Commun. (2020) 1–4.

[34] S.S. Patra, R. Govindaraj, S. Chowdhury, M.A. Shah, R. Patro, S. Rout, Energy efficient end device aware solution through SDN in edge-cloud platform, IEEE Access 10 (2022) 115192–115204.

[35] E.-S.M. Elkenawy, A.A. Alhussan, D.S. Khafaga, Z. Tarek, A.M. Elshewey, Greylag goose optimization and multilayer perceptron for enhancing lung cancer classification, Sci. Rep. 14 (2024) 23784.

[36] E.-S.M. El-Kenawy, A.A. Abdelhamid, Optimized ensemble algorithm for predicting metamaterial antenna parameters, Comput. Mater. Contin. 71 (3) (2022) 4989–5503.

[37] S. Mande, S.S.A. Begum, P. Durga, S.N. Mohanty, F. Moreira, Generalization analysis of ANN-based routing protocols for diverse vehicular Envi-ronments in VANETs, Frankl. Open 2025 (2025).

[38] A. Javadpour, F. Ja’fari, T. Taleb, M. Shojafar, B. Yang, SCEMA: an SDN-oriented cost-effective edge-based MTD approach, IEEE Trans. Inf. Forensics Secur. 18 (2023) 667–682.

[39] A. Javadpour, G. Wang, cTMvSDN: improving resource management using combination of Markov-process and TDMA in software-defined networking, J. Supercomput 78 (2022) 3477–3499.

[40] R. Yadav, Z. Weizhe, L. Keqin, L. Chuanyi, A.L. Asif, Managing overloaded hosts for energy-efficiency in cloud data centers, Clust. Comput. 3 (2021) 2001–2015.

[41] R.L. Yadav, Z. Weizhe, A.E. Ibrahim, D. Guozhong, S. Muhammad, A.L. Asif, P. Shiv, Smart healthcare: RL-based task offloading scheme for edge-enable sensor networks, IEEE Sens. J. 22 (2021) 24910–24918.

[42] B. Balakiruthiga, P.D. Lakshmi, S.N. Mohanty, P.P. Kumar, K. Shankar, Segment routing-based energy aware routing for software defined data center, Cogn. Systems Res. 64 (4) (2020) 146–163.

[43] S. Sendra, et al., Power saving and energy optimization techniques for Wireless Sensor Networks, J. Commun. 6 (6) (2011) 439-459.